\documentclass[conference,letterpaper]{IEEEtran}
\IEEEoverridecommandlockouts
\usepackage{cite}
\usepackage{amsmath,amssymb,amsfonts}
\usepackage{algorithmic}
\usepackage{graphicx}
\usepackage{textcomp}
\usepackage{xcolor}
\usepackage{comment}
\usepackage{mathtools}
\usepackage{calc}

\def\BibTeX{{\rm B\kern-.05em{\sc i\kern-.025em b}\kern-.08em
    T\kern-.1667em\lower.7ex\hbox{E}\kern-.125emX}}

\usepackage{amsmath,amssymb,amsthm}
\usepackage{tikz}
\usetikzlibrary{arrows.meta,positioning,fit,backgrounds}
\usepackage{fontawesome5}

\newtheorem{definition}{Definition}[section]
\newtheorem{theorem}{Theorem}[section]
\newtheorem{lemma}[theorem]{Lemma}

\begin{document}

\title{Revisiting SPIR-Based PSI: A Computational Perspective
\thanks{This work has been supported by funding from Agentur für Innovation in der Cybersicherheit GmbH.
}
}

\author{\IEEEauthorblockN{Renate Schwank}
\IEEEauthorblockA{\textit{School of Computation, Information and Technology} \\
\textit{Technical University of Munich}\\
Munich, Germany \\
r.schwank@tum.de}
\and
\IEEEauthorblockN{Svenja Lage}
\IEEEauthorblockA{\textit{Institute of Communications and Navigation} \\
\textit{German Aerospace Center (DLR)}\\
Oberpfaffenhofen, Germany \\
svenja.lage@dlr.de}
}

\maketitle

\begin{abstract}
  Private Information Retrieval (PIR) and Private Set Intersection (PSI) are fundamental privacy-enhancing primitives with growing relevance in cloud-based applications. In the multi-server setting, information-theoretically secure PSI can be obtained from information-theoretically secure symmetric PIR. We extend this connection to the single-server setting by relaxing the security requirement from information-theoretic to computational guarantees. Our main result shows that any computationally secure symmetric PIR protocol can be transformed into a computationally secure PSI scheme, enabling a generic way to define new PSI schemes under widely used cryptographic assumptions.\\
\end{abstract}


\section{Introduction}
Private Information Retrieval (PIR), introduced in 1998 by Chor, Kushilevitz, Goldreich, and Sudan \cite{ChorEtAl1998}, enables a client to retrieve a file from a server without revealing which file is being accessed. In the standard PIR model, the server learns nothing about the client's query; however, the client may obtain information about other entries in the database. Consequently, PIR protocols guarantee query privacy but do not ensure the privacy of the database itself.  A symmetric extension, known as symmetric PIR (SPIR) \cite{ChorEtAl1998Sym}, strengthens this notion. In addition to preserving query privacy, SPIR protocols ensure that the client learns nothing about any database entry other than the one explicitly requested. Thus, SPIR archives both query privacy and database privacy.  \\

(S)PIR protocols are typically studied in two different security models. In the information-theoretic setting, privacy holds unconditionally, even against computationally unbounded adversaries. This strong guarantee, however, comes at a significant cost: In the single-server scenario, it requires downloading the entire database \cite{ChorEtAl1998}, rendering this approach impractical for large databases. To obtain meaningful efficiency, information-theoretic (S)PIR constructions rely on multiple non-colluding servers, each holding a complete copy of the database. While this reduces communication costs, the assumption of non-colluding servers introduces a strong trust assumption that is often unrealistic in practice. \\
In contrast, the computational setting assumes bounded adversaries and bases security on well-established hardness assumptions. This enables efficient protocols even in the single-server setting and avoids the need for non-colluding infrastructure. As a result, computationally secure (S)PIR is more practical for arbitrary applications and will therefore be the focus of our work. While early constructions based on number-theoretic assumptions suffered from high communication and computational costs \cite{Cachin1999, Chang2004, Sion2007}, modern approaches, particularly those based on lattice cryptography, achieve sublinear communication complexity and simultaneously offer post-quantum security (e.g. compare \cite{Spiral2022,SimplePIR}). \\

While PIR focuses on private data access, Private Set Intersection (PSI) addresses the task of privately computing relations between datasets. Introduced in 2004 \cite{freedman2004efficient}, PSI allows two parties, typically referred to as client and server, to compute the intersection of their datasets without revealing any additional information about non-intersecting elements. Depending on the setting, the output may be revealed only to one party or to both parties. Similarly to PIR, PSI can be realized under both information-theoretic and computational security assumptions. In the information-theoretic setting, PSI provides unconditional privacy but practical constructions rely on additional assumptions such as additional non-colluding servers or secret sharing (e.g. see \cite{WangBanawanUlukus,LiWu}). In contrast, the computational setting enables efficient PSI protocols in the standard two-party model under well-established hardness assumptions \cite{MoralesEtAl}. Such constructions typically employ cryptographic building blocks including oblivious transfer \cite{Pinkas2019,Pinkas2020,Wu2025}, oblivious pseudorandom functions \cite{Kolesnikov2016,Qiang2025,Chase2020}, homomorphic encryption  \cite{Chen2017,Jiang2022} and hashing-based techniques such as Bloom filters \cite{Dong2013,Ruan2025}.  \\

A close connection between SPIR and PSI in the information-theoretic setting was established by Wang et al. \cite{wang2021private}. They showed that any information-theoretically secure SPIR protocol can be transformed into an information-theoretically secure PSI protocol. However, no analogous general transformation is known in the computational setting. \\

In this work, we close this gap. We show that any computationally secure SPIR protocol can be generically transformed into a computationally secure PSI scheme. Our result lifts the previously known connection from the information-theoretic to the computational setting, thereby aligning theoretical insights with practical requirements. In particular, it provides a new design approach for constructing efficient two-party PSI protocols from advances in SPIR.  \\

After introducing fundamental notions, we revisit the PSI-from-SPIR construction of \cite{wang2021private} in Section \ref{sec_construction}. Section \ref{sec_comp_PIR2PSI} presents our main contribution -- the extension in the computational security setting, while Section \ref{sec_prac} provides practical consequences concerning the communication and computational costs of our construction.  \\

\section{Preliminaries} \label{sec_prelim}
Throughout this paper, we assume a semi-honest adversarial model, in which all parties follow the protocol as specified but may attempt to infer additional information from the messages they receive. To formalize the computational privacy notion for SPIR and PSI protocols, we recall the following definition of computational indistinguishability.
    
\begin{definition}[Computational Indistinguishability \cite{Goldreich_2004}] \label{def_compIndist}
        Let $X = \{X_\lambda\}_{\lambda \in \mathbb{N}}$ and $Y = \{Y_\lambda\}_{\lambda \in \mathbb{N}}$ be two families of random variables. Let $\mathcal{D}$ be any probabilistic polynomial-time (PPT) distinguisher. Then $X$ and $Y$ are said to be \emph{computationally indistinguishable}, denoted by $X \overset{c}{\equiv} Y$, if
        \begin{align*}\label{CompIndist}
            |Pr(\mathcal{D}(X_\lambda) = 1) - Pr(\mathcal{D}(Y_\lambda) = 1)| < \frac{1}{p(\lambda)}
        \end{align*}
        for every positive polynomial $p$ and $\lambda$ sufficiently large. 
\end{definition}

\subsection{Security notions for computational SPIR}

The subsequent definitions describe the standard notion of computational security for SPIR schemes, following the formulation in \cite{lin2022xspir}. We consider a setting with a single client and a single server. The server holds a database $\mathcal{S}=(x_1,\ldots,x_K)$ consisting of $K$ files. The client aims at retrieving file $x_i$ for some index $i\in[K]\coloneqq\{1,\ldots,K\}$ without revealing $i$ to the server. In the symmetric variant, the protocol additionally guarantees that the client learns no information about any file other than $x_i$.\\

\begin{figure}
    \centering
    \resizebox{0.9\linewidth}{!}{
       \begin{tikzpicture}[
        font=\small,
        >=Latex,
        node distance=9mm and 18mm,
        party/.style={
            draw,
            thick,
            rounded corners=2pt,
            minimum width=28mm,
            minimum height=9mm,
            fill=black!3,
            align=center
        },
        comp/.style={
            draw,
            rounded corners=2pt,
            minimum width=38mm,
            minimum height=11mm,
            inner sep=4pt,
            align=center
        },
        flow/.style={->, thick},
        note/.style={font=\footnotesize, align=center}
    ]
    
    \node[party] (C) {\faUser \textsf{ Client}};
    \node[party, right=50mm of C] (S) {\faServer\textsf{ Server}};
    
    \node[comp, below=of C] (Ci) {Index of interest $i \in [K]$};
    \node[comp, below=of Ci] (Cq) {Query generation\\ $\mathsf{q}(i) \gets \text{Query}(i)$};
    \node[comp, below=18mm of Cq] (Cr) {File extraction \\$x_i \gets \mathsf{Extract}(r)$};
    
    \node[comp, below=of S, minimum width=42mm] (Sd) {Database $\mathcal{S}=(x_1,\dots,x_K)$};
    \node[comp, below=of Sd, minimum width=42mm] (Sa) {Response generation \\$r \gets \text{Response}(\mathsf{q}(i),\mathcal{S})$};
    
    \draw[flow] (Ci) -- (Cq);
    \draw[flow] (Sd) -- (Sa);
    
    \draw[flow, shorten >=1.5mm] (Cq.east) -- node[above, note] {$\mathsf{q}(i)$} (Sa.west);
    \draw[flow,shorten <=1mm] (Sa.west) -- node[below, note] {$r$} (Cr.east);

    \begin{scope}[on background layer]
        \node[draw, rounded corners=3pt, inner sep=6pt, fit=(Ci)(Cq)(Cr)] {};
        \node[draw, rounded corners=3pt, inner sep=6pt, fit=(Sd)(Sa)] {};
    \end{scope}
    
    \end{tikzpicture}}
    \caption{Schematic description of an SPIR protocol.}
    \label{PIR}
\end{figure}
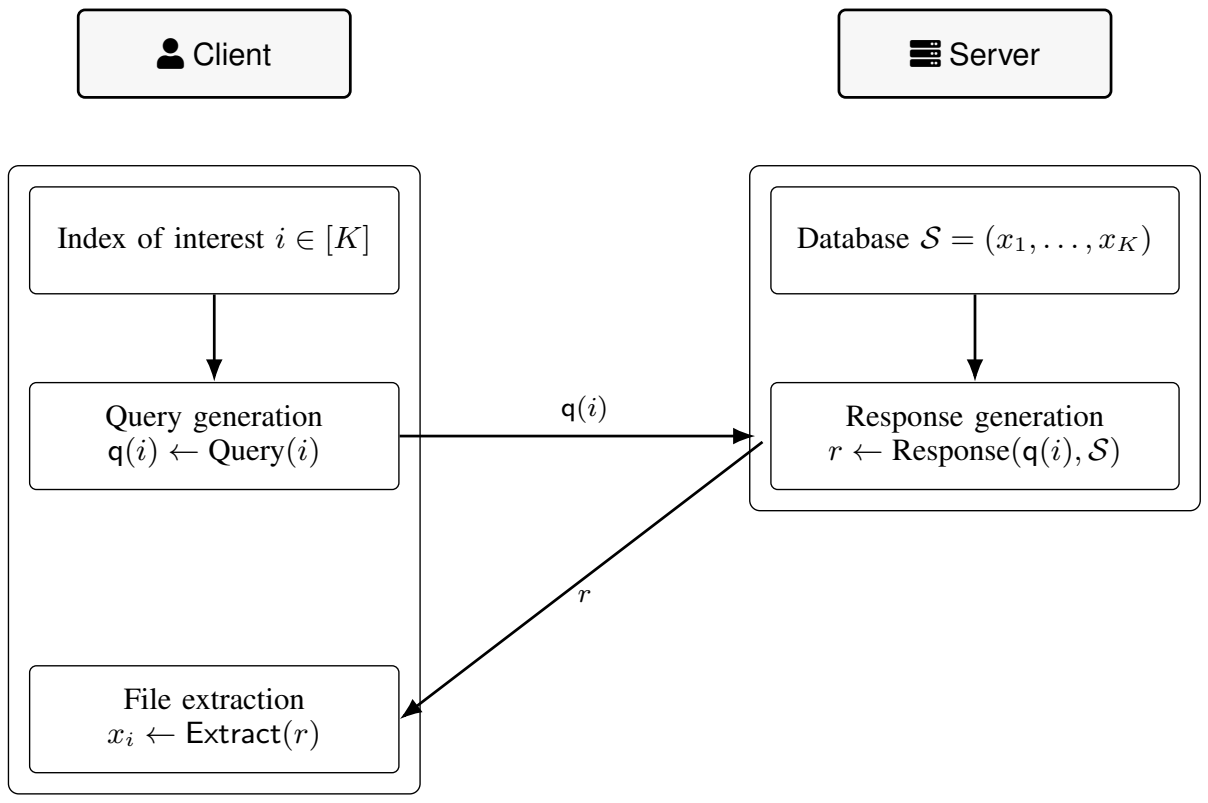

An SPIR scheme consists of the following three PPT algorithms.
\begin{itemize}
    \item Query($\cdot$) -- executed by the client to generate a query, 
    \item Response($\cdot$,$\cdot$) -- executed by the server to compute a response based on the query and the database, and
    \item Extract($\cdot$) -- executed by the client to recover the requested file from the server's response.
\end{itemize}
 A schematic overview of the protocol is shown in Figure \ref{PIR}. To retrieve file $x_i$ for some $i\in[K]$, the client computes $q(i)\leftarrow \text{Query}(i)$ and sends it to the server. Upon receiving $q(i)$, the server computes a response $r\gets$Response$(q(i),\mathcal{S})$ and returns it to the client. Finally, the client outputs $x_i\gets$ Extract$(r)$. The scheme is correct, if for all $i\in[K]$, the client can recover $x_i$ from the server's response. Since we present a general transformation from arbitrary SPIR schemes to PSI, we assume that the underlying SPIR protocols satisfy correctness.

\begin{definition}[Query Privacy]
		An SPIR scheme is \emph{query private} if for any two file indices $i, j \in [K]$, the query distributions $q(i) \leftarrow \text{Query}(i)$ and $q(j) \leftarrow \text{Query}(j)$ are computationally indistinguishable, i.e.
        Query($i$) $\overset{c}{\equiv}$ Query($j$).
        
	\end{definition}
    
	Query privacy alone suffices for general PIR protocols. Symmetric schemes, however, additionally require that the client learns nothing but the requested file content, formally defined as follows.
    
	\begin{definition}[Database Privacy]
		An SPIR scheme is \emph{data private} if for every index $i \in [K]$, every query $q(i) \leftarrow \text{Query}(i)$, and every database $\mathcal{S}'$ coinciding with $\mathcal{S}$ on the $i$-th index and being arbitrary elsewhere, the distributions $r \leftarrow \text{Response}(q(i), \mathcal{S})$ and $r' \leftarrow \text{Response}(q(i), \mathcal{S}')$ are computationally indistinguishable, i.e., Response($q(i), \mathcal{S}$) $\overset{c}{\equiv}$ Response($q(i), \mathcal{S}'$).
	\end{definition}

	\subsection{Security notions for computational PSI}
     For computational PSI, we consider a setting with a single client $C$ and a single server $S$, holding private sets $\mathcal{C}$ and $\mathcal{S}$. The parties aim at computing the intersection $\mathcal{C}\cap \mathcal{S}$ without revealing any additional information about their individual sets. For simplicity, we focus on the setting, in which only the client learns the intersection. However, our result can be readily adapted to the symmetric setting, where both parties obtain the result. \\ 

    In contrast to PIR protocols, which admit a canonical three-algorithm structure (cf. Figure \ref{PIR}), PSI protocols exhibit a wide variety of designs. In particular, they differ in the number of communication rounds as well as in the distribution of computational effort between the participating parties. The diversity is inherent to PSI and driven by the underlying application scenarios. Protocols that are efficient in the balanced setting, where $|\mathcal{C}|\approx |\mathcal{S}|$, may perform poorly in the unbalanced setting with $|\mathcal{C}|\gg |\mathcal{S}|$ or $|\mathcal{C}|\ll |\mathcal{S}|$, and vice versa. Moreover, different assumptions on the computational capabilities of the client and the server lead to fundamentally different design approaches. We refer to  \cite{Liang2020} for an attempt to formalize a unified framework for PSI protocols, as well as for an overview of existing constructions.   \\
    
    To formalize the privacy guarantees of PSI, we recall the concept of a view, as introduced in \cite{Goldreich_2004} and \cite{Goldreich_2001}. Informally, the view of a party captures all information available to it during protocol execution, including its input, internal randomness, and all messages received.

	\begin{definition}[View]
		Let $C$ and $S$ be two interactive parties executing a protocol $\pi$ with private inputs $\mathcal{C}$ and $\mathcal{S}$, respectively. Let $x_P$ be the input of party $P\in\{C,S\}$ to $\pi$, let $rand_P$ denote the internal randomness of $P$, and $(m_1, \ldots, m_t)$ the tuple of messages $P$ receives during the execution of $\pi$. The \emph{view} of $P$ when executing $\pi$ is 
        \begin{align*}
            \text{View}_P^\pi(\mathcal{C},\mathcal{S})=(x_{P}, rand_P, m_1, \ldots, m_t).
        \end{align*}
	\end{definition}

    Building on this notion, we formalize PSI privacy following the framework of Goldreich  \cite{Goldreich_2004} and its reformulation in \cite{cristofaro2011fast}. Intuitively, a protocol is secure if, during protocol execution, the view of each party can be simulated -- up to computational indistinguishability -- by a PPT algorithm that only has access to the information legitimately available to that party.

	\begin{definition}[Client Privacy]
		Let $\text{View}^\pi_{S}(\mathcal{C}, \mathcal{S})$ be the view of the server when executing a PSI protocol $\pi$ on inputs $\mathcal{C}$ and $\mathcal{S}$. The scheme guarantees \emph{client privacy} if there exits a PPT algorithm $\mathcal{A}$ such that

        \begin{align*}
            \mathcal{A}(\mathcal{S}, \perp)  \overset{c}{\equiv}\text{View}^\pi_S(\mathcal{C}, \mathcal{S})
        \end{align*}
        for all input sets $\mathcal{C}, \mathcal{S}$. 
	\end{definition}

	\begin{definition}[Server Privacy]
		Let $\text{View}^\pi_C(\mathcal{C}, \mathcal{S})$ be the view of the client when executing a PSI protocol $\pi$ on inputs $\mathcal{C}$ and $\mathcal{S}$. The scheme guarantees \emph{server privacy} if there exists a PPT algorithm $\mathcal{B}$ such that
        \begin{align*}
            \mathcal{B}(\mathcal{C}, \mathcal{C} \cap \mathcal{S})\overset{c}{\equiv}\text{View}^\pi_C(\mathcal{C}, \mathcal{S})
        \end{align*}
        for all input sets $\mathcal{C}, \mathcal{S}$. \\

	\end{definition}

\section{Underlying SPIR-to-PSI conversion} \label{sec_construction}
In \cite{wang2021private}, the authors proposed the following procedure to construct a PSI scheme from an SPIR protocol under the assumption of two semi-honest parties. Let a client $C$ and a server $S$ hold private input sets $\mathcal{C}$ and $\mathcal{S}$, respectively. Again, the parties aim at privately computing the set intersection $\mathcal{C}\cap\mathcal{S}$. Assume that both sets are subsets of a larger finite, publicly known universal set $\mathcal{U}=\{u_1,\ldots,u_K\}$ with $|\mathcal{U}|\eqqcolon K$ and $\mathcal{C}\cup\mathcal{S}\subseteq \mathcal{U}$.  
We further assume that all set sizes are public. Note that in many applications, the set size is not considered sensitive information and hence, this is a reasonable assumption. If, in contrast, the size of the sets reveals critical information, alternative methods would be required; however, this case is outside the scope of the present work.\\
If both parties are to learn the intersection, the protocol is initiated by the party holding the smaller set to reduce computational costs; otherwise, the party interested in the intersection initiates the protocol. Without loss of generality, we assume that the client $C$ is the initiating party. We further assume access to an underlying SPIR scheme, on which we can base our construction. \\

\begin{figure}
    \centering
    \resizebox{0.9\linewidth}{!}{
       \begin{tikzpicture}[
        font=\small,
        >=Latex,
        node distance=9mm and 18mm,
        party/.style={
            draw,
            thick,
            rounded corners=2pt,
            minimum width=28mm,
            minimum height=11mm,
            fill=black!3,
            align=center
        },
        comp/.style={
            draw,
            rounded corners=2pt,
            minimum width=38mm,
            minimum height=11mm,
            inner sep=4pt,
            align=center
        },
        flow/.style={->, thick},
        note/.style={font=\footnotesize, align=center}
    ]
    
    \node[party] (C) {\faUser \textsf{ Client}};
    \node[party, right=50mm of C] (S) {\faServer\textsf{ Server}};
    
    \node[comp, below=of C] (Ci) {Private set $\mathcal{C}$};
    \node[comp, below=of Ci] (Cq) {Incidence vector $X_{\mathcal{C}}$};
    \node[comp, below=of Cq] (Cqu) {PIR query generation\\
    $q(i)\gets \text{Query}(i)$ for all \\$i\in[K]$ with $X_{\mathcal{C}}(i)=1$};
    
    \node[comp, below=12mm of Cqu] (Cr) {Index extraction\\
    $X_{\mathcal{S}}(i_s)=\text{Extract}(r_s)$ \\
    for $s=1,\ldots,n$};

    \node[comp, below= of Cr] (Cl) {
    Intersection computation\\ $\mathcal{C}\cap\mathcal{S}$};
    
    \node[comp, below=of S, minimum width=42mm] (Sd) {Private set $\mathcal{S}$};
    \node[comp, below=of Sd, minimum width=42mm] (Sa) {Incidence vector $X_{\mathcal{S}}$};
    \node[comp, below=of Sa, minimum width=42mm] (Sq) {Response generation\\ $r_s = \text{Response}(\mathsf{q}({i_s}),X_\mathcal{S})$ \\ for $s=1,\ldots,n$};
    
    \draw[flow] (Ci) -- (Cq);
    \draw[flow] (Sd) -- (Sa);
    \draw[flow] (Cq) -- (Cqu);
    \draw[flow] (Sa) -- (Sq);
    \draw[flow] (Cr) -- (Cl);
    
    \draw[flow, shorten >=1.5mm] (Cqu.east) -- node[above, note] {$\mathsf{q}(i_1), \ldots, \mathsf{q}(i_{n})$} (Sq.west);
    \draw[flow,shorten <=1mm] (Sq.west) --  (Cr.east);

    \node at (4,-8) {$r_1,\ldots,r_n$};
    
    \begin{scope}[on background layer]
        \node[draw, rounded corners=3pt, inner sep=6pt, fit=(Ci)(Cq)(Cr)(Cl)] {};
        \node[draw, rounded corners=3pt, inner sep=6pt, fit=(Sq)(Sd)(Sa)] {};
    \end{scope}
    
    \end{tikzpicture}}
    \caption{Schematic description of the PSI-from-SPIR protocol as descripted in Section \ref{sec_construction}.}
    \label{PSI-from-SPIR}
\end{figure}
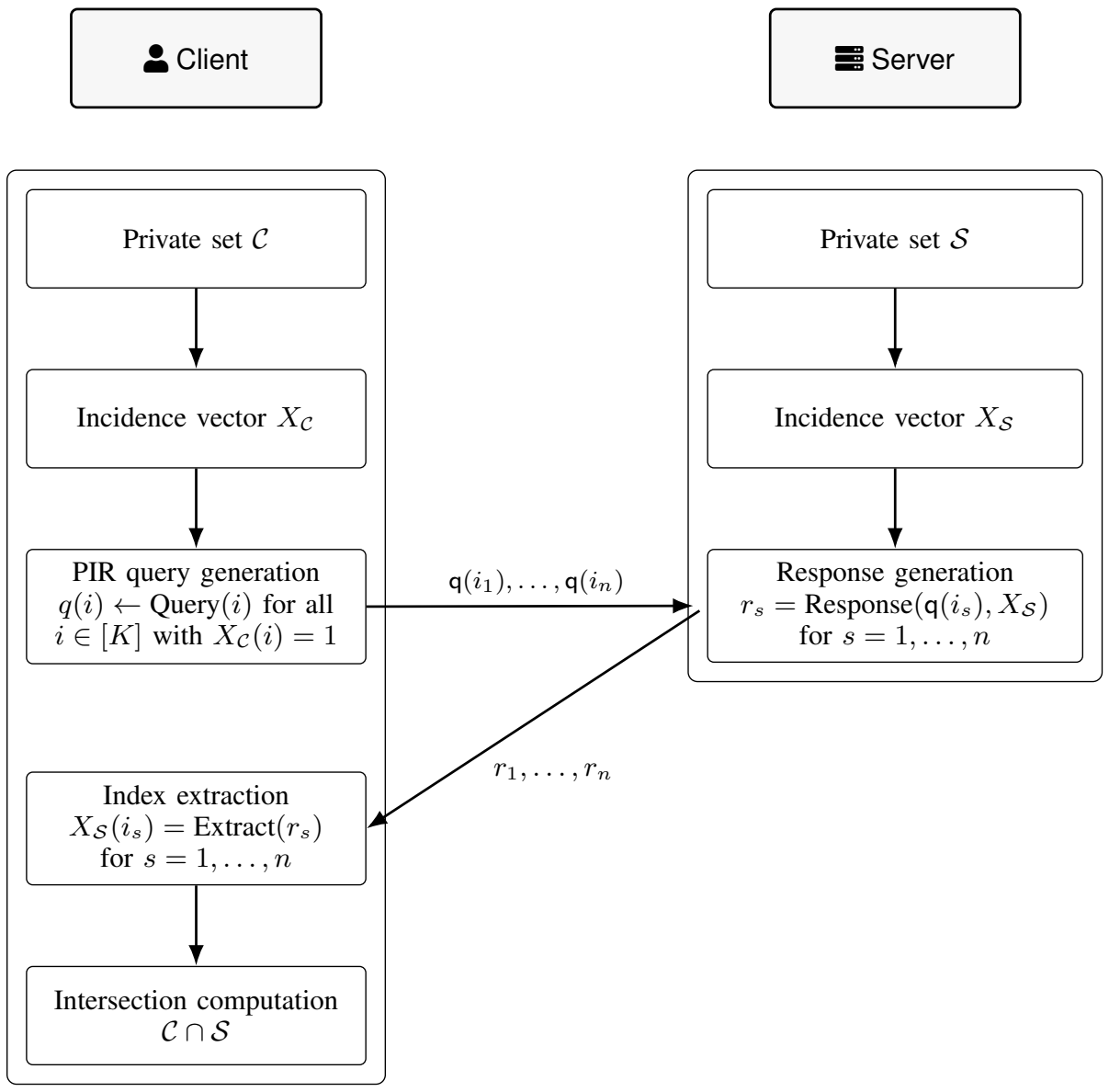

The sets $\mathcal{C}$ and $\mathcal{S}$ are first represented as incidence vectors $X_A\in\mathbb{F}_2^{K}$ for $A\in\{\mathcal{C},\mathcal{S}\}$, where 
	\begin{equation*}
		X_{A}(j) \coloneqq \begin{cases}
			1  &   \text{if } u_j \in A,\\
			0  &   \text{else}
		\end{cases}
	\end{equation*}
for every $j \in [K]$. Using the SPIR protocol, the client queries every index $j$ for which $X_{\mathcal{C}}(j) = 1$, and collects the corresponding responses $X_{\mathcal{S}}(j)\in\{0,1\}$. Let $n\coloneqq|\mathcal{C}|$ denote the number of elements in the client's private set $\mathcal{C}$.
Then the construction requires $n$ PIR query-response pairs, from which the intersection of indices can be derived as 
\begin{equation*}
    \{j\in[K] \, |\,  X_{\mathcal{C}}(j) = X_{\mathcal{S}}(j) = 1\}.
\end{equation*}
Finally, mapping the indices back to set elements in $\mathcal{U}$ yields the desired intersection $\mathcal{C} \cap \mathcal{S}$. A schematic description of the resulting PSI protocol is displayed in Figure \ref{PSI-from-SPIR}. The correctness of the protocol follows immediately from the one-to-one correspondence between indices and set elements. The security of this construction, however, relies crucially on the assumption that both parties behave semi-honestly. In particular, if the client deviates from the protocol and queries elements outside $\mathcal{C}$, it could gradually learn $\mathcal{S}$ over time.\\

In \cite{wang2021private}, it was shown that when instantiated with an information-theoretically secure SPIR protocol, this construction yields an information-theoretically secure PSI scheme. In the following, we extend this approach to the computational setting by replacing the underlying SPIR primitive with a computationally secure variant. While the above construction itself remains unchanged, the resulting security guarantees require a separate analysis in the computational setting.  \\

\section{Connection for computationally secure SPIRs} \label{sec_comp_PIR2PSI}
Building on the construction from Section \ref{sec_construction}, we now analyze its security in the computational setting. To this end, we instantiate the construction with a computationally secure SPIR protocol. Our goal is to show that, in the semi-honest setting, the resulting PSI protocol inherits the security guarantees of the underlying SPIR scheme. Thereby, we obtain PSI schemes in the two-party setting without the need to rely on additional trust assumptions. \\

Let $\pi$ denote the PSI protocol arising from the construction in Section \ref{sec_construction} when instantiated with a computationally secure SPIR protocol with security parameter $\lambda$. Recall that $n$ denotes the cardinality of the client's private set $\mathcal{C}$ and that $n$ is publicly known.  \\

\subsubsection{SPIR privacy implies PSI privacy}\label{PIRtoPSIprivacy}
We first show that the privacy guarantees of the underlying SPIR scheme carry over to the resulting PSI protocol. The argument proceeds in two steps. First, we show that query privacy in SPIR implies client privacy in PSI. Second, we prove that database privacy in SPIR implies server privacy in the resulting PSI protocol.

\begin{lemma} \label{Query2Client}
		 Let Query$(\cdot)$ be the query generation algorithm of the SPIR protocol underlying $\pi$. If the distributions 
        \begin{align*}
            q(i) \leftarrow \text{Query}(i) \text{ and }q(j)\leftarrow \text{Query}(j)
        \end{align*}
        are computationally indistinguishable for all $i, j\in [K]$ with security parameter $\lambda$, then there exists a PPT algorithm $\mathcal{A}$ able to simulate the server's view in the PSI protocol $\pi$, i.e., 
        \begin{align*}
            \mathcal{A}(\mathcal{S}, \perp) \overset{c}{\equiv} \text{View}^\pi_S(\mathcal{S}, \mathcal{C})
        \end{align*}
        with a security level of $\lambda'=\lambda-\log_2(n)$. Consequently, query privacy of the SPIR protocols implies client privacy of the PSI construction. 
\end{lemma}

	\begin{proof}
        To define the PPT algorithm $\mathcal{A}$, we take an approach similar to that of \cite{abadi2016delegated}. The algorithm $\mathcal{A}$ proceeds as follows:
		\begin{itemize}
			\item Initialize an empty view and append the input set $\mathcal{S}$.
			\item Choose uniform randomness $rand'$ and append it to the view.
			\item For each $s\in[n]$, repeat the subsequent steps.  
			\begin{itemize}
    				\item Randomly choose an index $i_s \in [K]$.
    				\item Generate a query $q(i_s) \leftarrow \text{Query}(i_s)$.
    				\item Append $q(i_s)$ to the view.
			\end{itemize}
			\item Output the tuple $(\mathcal{S}, rand', q(i_1), \ldots, q(i_n))$.
		\end{itemize}
        Since the query generating algorithm Query($\cdot$) runs in polynomial time, $\mathcal{A}$ is a PPT algorithm likewise. \\        

        It remains to prove that the output of the algorithm $\mathcal{A}$ is computationally indistinguishable from the server's view during protocol execution. Recall that the server's view in the PSI protocol $\pi$ on inputs $\mathcal{C}$ and $\mathcal{S}$ with $|\mathcal{C}|=n$ is given by 
        \begin{align*}
            \text{View}_S^\pi(\mathcal{C}, \mathcal{S}) = (\mathcal{S}, rand, q(j_1), \ldots, q(j_n))
        \end{align*}
         where $rand$ is the server's randomness and $q(j_t)$ are the client's queries to the server for $t=1,\ldots,n$. Comparing this with the output of the PPT algorithm $\mathcal{A}$, we observe that the first entry $\mathcal{S}$ is identical, and both $rand$ and $rand'$ are uniformly random numbers. Hence, the algorithm $\mathcal{A}$ is able to simulate the first two components of the view in an indistinguishable manner. Moreover, since query privacy for SPIR is assumed, all $q(i_s)$ and $q(j_t)$ are pairwise computationally indistinguishable with security level $\lambda$. A hybrid argument as in \cite[Sec. 3.2.3]{Goldreich_2001} shows that 
        \begin{align*}
            X\coloneqq (q(i_1),\ldots,q(i_n))\overset{c}{\equiv} (q(j_1),\ldots,q(j_n))\eqqcolon Y.
        \end{align*}  
        This argument, however, yields a different security level for the indistinguishability of the random variables $X$ and $Y$. In detail, any PPT distinguisher $\mathcal{D}$ has an advantage of 
        \begin{align*}
           |Pr(\mathcal{D}(X) = 1) - Pr(\mathcal{D}(Y) = 1)|\leq n2^{-\lambda}
        \end{align*}
        such that $X$ and $Y$ are computationally indistinguishable with security level $\lambda'=\lambda-\log_2(n)$. Thus, $\mathcal{A}(\mathcal{S}, \perp) \overset{c}{\equiv}\text{View}_S^\pi(\mathcal{C}, \mathcal{S})$ with security level $\lambda'$, as the choice of the server set $\mathcal{S}$ and the randomness $rand$ are independent of the queries.       
	\end{proof}

	For the second step, we adopt the above strategy to derive server privacy in the PSI protocol from database privacy of the underlying SPIR scheme.
	
	\begin{lemma} \label{Database2Server}
        Let Query$(\cdot)$ and Response$(\cdot,\cdot)$ be the query and response generation algorithms of the SPIR protocol underlying $\pi$. If for any index $i \in [K]$ with corresponding query $q(i) \leftarrow \text{Query(i)}$ and any two databases $\mathcal{S}$, $\mathcal{S}'$ with $X_{\mathcal{S}}(i) = X_{\mathcal{S}'}(i)$, the distributions 
        \begin{align*}
            r_1\gets\text{Response}(q(i), \mathcal{S}) \text{ and }r_2\gets\text{Response}(q(i), \mathcal{S}')
        \end{align*}
         are computationally indistinguishable with security level $\lambda$, then there exists a PPT algorithm $\mathcal{B}$ able to simulate the client's view on the PSI protocol $\pi$, i.e.,
        \begin{align*}
         \mathcal{B}(\mathcal{C}, \mathcal{C} \cap \mathcal{S})\overset{c}{\equiv} \text{View}^\pi_C(\mathcal{C}, \mathcal{S})   
        \end{align*}
        with a security level of $\lambda'=\lambda-\log_2(n)$. Consequently, database privacy of the SPIR protocol implies server privacy of the PSI protocol. 
	\end{lemma}

	\begin{proof}		
		Let $\mathcal{C}=\{u_{i_1},\ldots,u_{i_n}\}$. The algorithm $\mathcal{B}$ proceeds as follows. 
		\begin{itemize}
			\item Initialize an empty view and append the input set $\mathcal{C}$.
			\item Choose uniform randomness $rand'$ and append it to the view.
			\item For each $s \in [n]$, repeat the subsequent steps.
			\begin{itemize}
				\item Set up a random server set $\mathcal{S}'\subseteq\mathcal{U}$ that contains $u_{i_s}$ if and only if $u_{i_s} \in \mathcal{C} \cap \mathcal{S}$.  
				\item Generate a query $q(i_s) \leftarrow \text{Query}(i_s)$. 
				\item Generate a response $r'(i_s) \leftarrow \text{Response}(q(i_s), \mathcal{S}')$. 
				\item Append $r'(i_s)$ to the view.
			\end{itemize}
			\item Output the tuple $(\mathcal{C}, rand', r'(i_1), \ldots, r'(i_n))$.
		\end{itemize}

        Remark that the set $\mathcal{S}'$ may consist of the single element $u_{i_s}$ or even be empty if $u_{i_s}\notin \mathcal{C}\cap\mathcal{S}$.  Since the query generating algorithm Query($\cdot$) and the response generating algorithm Response$(\cdot,\cdot)$ run in polynomial time, $\mathcal{B}$ is a PPT algorithm likewise.\\   
		  Recall that the client's view, when executing the PSI protocol $\pi$ on inputs $\mathcal{C}$ and $\mathcal{S}$ with $|\mathcal{C}| =n$, is given by 
          \begin{align*}
              \text{View}_C^\pi(\mathcal{C}, \mathcal{S}) = (\mathcal{C}, rand, r(i_1), \ldots, r(i_n)),
          \end{align*}
          where $rand$ is the client's randomness and each $r(i_s) \leftarrow \text{Response}(q(i_s), \mathcal{S})$ is the response received for query $q(i_s)$, $s \in [n]$. Following the line of reasoning in the proof of Lemma \ref{Query2Client}, it suffices to show computational indistinguishability of $(r(i_1), \ldots, r(i_n))$ and $(r'(i_1), \ldots, r'(i_n))$. Since $\mathcal{C} \cap \mathcal{S}$ is an input to $\mathcal{B}$, we can choose the new server set $\mathcal{S}'$ such that $\mathcal{S}$ and $\mathcal{S}'$ coincide on file $u_{i_s}$ for any $i_s$. Then with the assumption of database privacy, $r(i_s) \overset{c}{\equiv} r'(i_s)$ for all $s \in [n]$ with security level $\lambda$. By another inductive argument, it follows that 
          \begin{align*}
              (r(i_1), \ldots, r(i_n)) \overset{c}{\equiv} (r'(i_1), \ldots, r'(i_n)),
          \end{align*}
          where again, the security level needs to be adapted to $\lambda'=\lambda-\log_2(n)$.
	\end{proof}

  Combining Lemma \ref{Query2Client} and Lemma \ref{Database2Server}, we conclude that instantiating the construction with any computationally secure SPIR scheme yields a PSI scheme that inherits computational security. \\

	\subsubsection{PSI privacy implies SPIR privacy}
    In the previous Section \ref{PIRtoPSIprivacy}, we reason about the security guarantees along the typical direction of the construction that starts from a given secure SPIR protocol, derives a PSI scheme, and establishes its security by relying on the security guarantees of the underlying SPIR scheme. Now, however, we investigate the converse direction, which is primarily of theoretical interest. The security argument presented below demonstrates that security of the constructed PSI scheme already implies security of the underlying SPIR protocol.\\

    We begin by demonstrating that client privacy in PSI implies query privacy in SPIR. Subsequently, we establish that server privacy for PSI ensures database privacy of the underlying SPIR protocol. 
	
	\begin{lemma} \label{Client2Query}
        Let Query$(\cdot)$ be the query generation algorithm of the SPIR protocol underlying $\pi$.	Further, let $\mathcal{A}$ be a PPT algorithm simulating the server's view when executing the PSI protocol $\pi$. If
        \begin{align*}
            \mathcal{A}(\mathcal{S}, \perp)  \overset{c}{\equiv}\text{View}^\pi_S(\mathcal{C}, \mathcal{S})
        \end{align*}
        with security level $\lambda'$, then 
        \begin{align*}
            \text{Query}(i) \overset{c}{\equiv} \text{Query}(j)
        \end{align*}
        for all $i,j\in[K]$ with security level $\lambda\geq\lambda'$. Consequently, client privacy of the PSI protocol implies query privacy of the underlying SPIR scheme. 
	\end{lemma}

    \begin{proof}
		   We first point out that the server's view depends on $|\mathcal{C}|$, as this determines the number of queries in the view tuple. In our basic SPIR setting, one file is requested at a time, so each query message corresponds to a singleton set $\mathcal{C}$. Hence, from this point onward, we concentrate on singleton sets. For such we have $\text{View}_S^\pi(\mathcal{C}, \mathcal{S}) = (\mathcal{S}, rand, q(i))$, where $rand$ is the server's randomness, $\mathcal{C} = \{u_i\}$ and $q(i) \leftarrow \text{Query}(i)$ is the query generated for some file index $i \in [K]$. \\
		  Assume that there exist indices $i\neq j$ such that the distributions Query($i$) and Query($j$) are computationally distinguishable. In particular, this implies that the views $(\mathcal{S}, rand, q(i))$ and $(\mathcal{S}, rand, q(j))$ are computationally distinguishable. However, the simulator $\mathcal{A}$ takes as input only $\mathcal{S}$ and public parameters. It cannot access $i$ and $j$ and therefore must produce outputs for $\mathcal{C}=\{u_i\}$ and $\mathcal{C}=\{u_j\}$, which are computationally indistinguishable. 
        By our assumptions, these outputs simulate the views $(\mathcal{S}, rand, q(i))$ and $(\mathcal{S}, rand, q(j))$, respectively. This contradicts the assumption that the real views are distinguishable. Consequently, we obtain 
        \begin{align*}
            \text{Query}(i) \overset{c}{\equiv} \text{Query}(j)
        \end{align*}
        for all $i,j\in[K]$. Since any PPT distinguisher with advantage $\epsilon$ for individual queries can be directly transformed into a distinguisher for the entire view with the same advantage, it follows that $\lambda\geq \lambda'$. That is, the security level of the underlying SPIR protocol is at least as high as the security level of the PSI scheme.
\end{proof}

The final step in establishing the overall result is to show that database privacy for SPIR follows from server privacy for PSI.
	
	\begin{lemma} \label{Server2Database}
        Let Query$(\cdot)$ and Response$(\cdot,\cdot)$ be the query and response generation algorithms of the SPIR protocol underlying $\pi$.
		Further, let $\mathcal{B}$ be a PPT algorithm simulating the client's view when executing the PSI protocol $\pi$. If 
        \begin{align*}
            \mathcal{B}(\mathcal{C}, \mathcal{C} \cap \mathcal{S})\overset{c}{\equiv}\text{View}^\pi_C(\mathcal{C}, \mathcal{S})
        \end{align*}
        with security level $\lambda'$, then 
        \begin{align*}
            \text{Response}(q(i), \mathcal{S}) \overset{c}{\equiv} \text{Response}(q(i),\mathcal{S}')
        \end{align*}
        for all $i\in[K]$ and for all databases $\mathcal{S}, \mathcal{S}'$ that agree on index $i\in[K]$, i.e., $X_{\mathcal{S}}(i) = X_{\mathcal{S}'}(i)$, with security level $\lambda\geq \lambda'$. Consequently, server privacy of the PSI protocol implies database privacy of the underlying SPIR scheme. 
	\end{lemma}
	
	\begin{proof}
		The reasoning is analogous to Lemma \ref{Client2Query}, which is why we only give an outline of the proof.\\
		As already seen, considerations can be restricted to singleton sets, which now contain only single responses received by the client. Therefore, views are of the form $(\mathcal{C}, rand, r(i))$, where again $rand$ is some randomness and $r(i) \leftarrow \text{Response}(q(i), \mathcal{S})$ is the response to the query $q(i)$. We get a similar view when considering the database $\mathcal{S}'$.\\
		Assume that there exist databases $\mathcal{S}$ and $\mathcal{S}'$ with $X_{\mathcal{S}}(i) = X_{\mathcal{S}'}(i)$ for which the distributions $r(i) \leftarrow \text{Response}(q(i), \mathcal{S})$ and $r'(i) \leftarrow \text{Response}(q(i), \mathcal{S}')$ are computationally distinguishable. The condition $X_{\mathcal{S}}(i) = X_{\mathcal{S}'}(i)$ guarantees that the outcomes $\mathcal{B}$ produces for them are computationally indistinguishable, while at the same time they serve as simulations of two computationally distinguishable views $(\mathcal{C}, rand, r(i))$ and $(\mathcal{C}, rand, r'(i))$. Again, this yields the desired contradiction and the security level follows as in Lemma \ref{Client2Query}.
	\end{proof}

    Lemmas \ref{Client2Query} and \ref{Server2Database} establish that if a PSI scheme obtained via the construction from Section \ref{sec_construction} is computationally secure, then the underlying SPIR protocol must also be computationally secure. The following theorem summarizes the results from the entire section. 

    \begin{theorem}\label{MainTheorem}
        Let $\pi$ be a PSI protocol obtained from the construction in Section \ref{sec_construction} instantiated with an SPIR protocol under the semi-honest model. Then the following two statements hold.
        \begin{itemize}
            \item[1.] Computational security with security level $\lambda$ of the SPIR protocol implies computational security of the obtained PSI scheme with security level $\lambda'=\lambda-\log_2(n)$. 
            \item[2.] Computational security with security level $\lambda'$ of the obtained PSI scheme implies computational security of the underlying SPIR protocol with security level $\lambda\geq \lambda'$. 
        \end{itemize}
    \end{theorem}

Theorem \ref{MainTheorem} provides a blueprint for constructing new computationally secure PSI schemes. Beyond broadening the PSI landscape, it enables the exploration of constructions based on alternative hardness assumptions, provided underlying SPIR schemes exist. Consequently, this construction has the potential to enrich the PSI literature in the classical two-party scenario without additional trust assumptions. \\

\section{Practical Implications}\label{sec_prac}
The private computation of set intersections in PSI protocols incurs significant overhead in both communication and computation compared to non-private evaluations on plaintext data. Consequently, these two metrics are typically used to assess the efficiency of a PSI scheme and to compare it with existing approaches. While the concrete costs of the PSI-from-SPIR construction depend critically on the underlying SPIR scheme, we discuss relevant application scenarios as well as inherent limitations of our construction.

\subsection{Communication costs}
A standard metric for evaluating the efficiency of PSI protocols is their communication cost, defined as the total number of bits exchanged during protocol execution \cite{WangBanawanUlukus}. First note that for fixed private sets $\mathcal{C}$ and $\mathcal{S}$, different choices of the universal set $\mathcal{U}$ are possible. However, the underlying SPIR protocol operates on the database $X_{\mathcal{S}}$ with size $K=|\mathcal{U}|$, and this parameter directly affects both the query and the response size. Consequently, although the overall number of query-response pairs is independent of the choice of $\mathcal{U}$, the size of each individual query and response, measured in bits, depends on the size of $\mathcal{U}$. For many schemes such as \cite{SimplePIR} or \cite{lin2022xspir}, the query and response sizes scale sublinearly with the database size $K$, e.g. on the order of $\sqrt[d]{K}$ for some $d>1$. Nevertheless, whenever possible, the universal set should be chosen as small as possible to reduce communication overhead. \\

Another factor that affects the communication cost more cruically is the size of the client private set. Let $C_{SPIR}$ denote the communication costs of a single query-response pair in the underlying SPIR scheme. Then, a naive instantiation of our PSI-from-SPIR protocols incurs total communication costs 
\begin{align*}
    C_{PSI}=nC_{SPIR},
\end{align*}
where again $n=|\mathcal{C}|$ denotes the cardinality of the client's private set. Consequently, the construction is particularly efficient in the unbalanced setting where $|\mathcal{C}|\ll|\mathcal{S}|$. An additional advantage of this regime is that the reduction in security when transferring from SPIR to PSI, too, depends on $n$. Hence, smaller values of $n$ yield higher security levels for the resulting PSI protocol. Although this loss is only logarithmic in $n$, the construction performs more efficiently in the unbalanced setting. Recent advances in so-called batch PIR \cite{Mughees2023,Liu2024,Cao2025} can further improve the efficiency of our construction. In batch PIR, a client not only retrieves a single file but multiple files simultaneously. Such schemes are specifically optimized for handling multiple query-response pairs. Applying a symmetric variant of batch PIR to our construction can therefore reduce the communication costs compared to the naive approach.

\subsection{Computational costs}
Computational costs capture the operations performed by both the client and the server. We distinguish between two distinct scenarios. First, both parties may have comparable computational resources, in which case the goal is to minimize the costs for both sides. Second, the server may have significantly greater computational power than the client, and the objective is to reduce the computational burden primarily on the client side.\\

Again, the choice of the universal set $\mathcal{U}$, determining the size of the SPIR database $X_{\mathcal{S}}$, influences the computational costs. In particular, for the server, the effort required for response generation grows, as each file in the database needs to be processed \cite{ChorEtAl1998}. Due to larger query and response size, the computational costs on the client side also increases, albeit more moderately. Hence, to reduce computational costs, the universal set should be chosen as small as possible. \\

Since SPIR protocols typically assume that the server has substantial computational resources, most SPIR schemes aim at minimizing the client's workload while allowing more expensive computations on the server side. Consequently, our construction is particularly well suited for scenarios with unbalanced computational resources. A naive instantiation of our approach incurs computational costs of $n$ executions of the underlying SPIR protocol. In addition, a negligible computational effort is needed to transform both sets into incidence vectors and to compute the set intersection from the extracted indices $X_{\mathcal{S}}(i_s)\in\{0,1\}$ for $s=1,\ldots,n$ on the client side. Again, this highlights the efficiency of our construction in the unbalanced setting with small values of $n$, whereas we do not expect competitive results for balanced settings incorporating large values of $n$. However, optimizations for handling multiple queries, such as those used in batch PIR, can further reduce the computational burden on both sides. \\

\section{Conclusion}
We extend the known connection between SPIR and PIR from the information-theoretic to the computational setting. Specifically, we show that, in the semi-honest model, any computationally secure SPIR scheme can be transformed into a computationally secure PSI scheme. We further analyze the resulting security levels and discuss implications for practical purposes. In particular, the construction is best suitable for unbalanced settings with $|\mathcal{C}|\ll|\mathcal{S}|$ and scenarios in which the server has significantly greater computational resources than the client. Our construction provides a blueprint to derive new PSI schemes from existing SPIR protocols in the computational setting, further strengthening the connection between these primitives.   \\

\end{document}